\documentclass[12pt]{article}
\usepackage{authblk}
\usepackage{amssymb}
\usepackage{amsmath}
\usepackage{mathtools}
\usepackage{amscd}

\usepackage{ulem}
\usepackage[utf8]{inputenc}
\usepackage{hyperref}
\usepackage{t1enc}
\usepackage[mathscr]{eucal}
\usepackage{indentfirst}
\usepackage{graphicx}
\usepackage{subcaption}
\usepackage{wrapfig}
\usepackage{graphics}
\usepackage{pict2e}
\usepackage{epic}
\numberwithin{equation}{section}
\usepackage[margin=3cm]{geometry}
\usepackage{epstopdf}
\usepackage{url}
\usepackage{tikz}
\usepackage{pgfplots}
\usepackage{braids}
\usepackage{setspace}
\usepackage[authoryear]{natbib}
\setcitestyle{authoryear,open={(},close={)}}
\usepackage{makecell}
\makeatletter
\renewcommand{\maketitle}{
  \begin{center}
    {\Large \textbf{\@title} \par}
    \vspace{1cm}
    {\large \@author \par}
    \vspace{0.3em}
    {\normalsize \@date \par}
  \end{center}
  \vspace{1em}
}
\newcommand{\jc}{\textcolor{black}{}}
\newcommand{\jccc}{\textcolor{black}{}}

\usepackage{makecell}

\title{Estimating the causal effect of a cumulative exposure on an outcome in studies prone to confounding and irregular visits}
\author[1,2,3]{Mathilde Dicaire-Cartier}
\author[1]{Janie Coulombe}
\affil[1]{Department of Mathematics and Statistics,
Université de Montréal, Montréal, Canada}
\affil[2]{Institute for Medical Information Processing, Biometry and Epidemiology,
 LMU Munich, Munich, Germany}
\affil[3]{Munich Center for Machine Learning, Munich, Germany }
\begin{document}
\maketitle

\begin{abstract}
Methods have recently been proposed to address the challenges of confounding and irregular visits when aiming to study causal effects from longitudinal studies, but they mostly focused on acute exposure effects. This work instead proposes a methodology to estimate the causal effect of \jc{a} cumulative exposure on a continuous outcome in non-experimental longitudinal studies. Inverse Density of Treatment (IDT) and Inverse Intensity of Visits (IIV) weights are incorporated into estimating equations to yield the proposed Inverse Density Exposure and Monitoring estimator (IDEM). Using the properties of two-step estimators, we derive the asymptotic distribution of IDEM that is valid under \jc{a set of} standard regularity conditions. A simulation study is \jc{conducted} to evaluate the performance of the IDEM, compared to the ordinary least squares, IDT-weighted least squares and IIV-weighted least squares estimators. The four estimators are \jc{further} compared in \jc{a} causal analysis of the Phenobarb dataset available
in the {\tt{MEMSS}} package of the {\tt{CRAN}} repository in {\tt{R}}. In these data, we evaluate the causal effect of one $\mu$g/kg increase in phenobarbital dosage on its concentration in the blood in newborns.  
\end{abstract}

\section{Introduction}

Non-experimental data such as electronic medical records are often used to estimate the causal effect of an exposure on an outcome. However, estimating a causal effect is not trivial and the non-experimental nature of these data often leads to additional challenges in the inference when compared with randomized studies. In this work, we focus on the challenges of confounding and irregular observation of the outcome.

First take as an example the estimation of the causal effect of antihypertensive medication on blood pressure using data in which the exposure, being treated or not, was randomized. The causal effect broadly represents the outcome change due to receiving one treatment compared with the other (at the same time, in the same individuals). However, it is impossible to observe the blood pressure measurements of a patient if they had both been treated and not treated at the same time. To overcome this issue, one can use data from a sample of patients and estimate the causal effect by contrasting the outcomes of those who received the treatment, and those who did not. Based on this sample, we can artificially recover information on blood pressure outcomes that are missing (i.e., the so-called counterfactual outcomes) for each individual and estimate the average treatment effect (ATE), a parameter that tells us which drug has the best effect on average \citep[Sections 3.1 to 3.5]{whatif}.

\jc{The estimation of the causal effect depends on the study design used for data collection.} In randomized studies, randomization ensures that exposure groups are exchangeable, i.e., that patient characteristics that also affect their outcome are balanced on average across exposure groups, which is why the ATE can be estimated by taking the difference in mean outcomes between the two groups directly \citep[Section 2.1]{whatif}. \jccc{However,} in many cases, randomized study data are not available to answer a research question and instead one must resort to non-experimental data from observational studies. In observational studies, exposures are not prescribed randomly and patients receiving different exposures often have different characteristics to begin with,  because \jccc{exposures depend on patient personal evolving characteristics and treatment indication}. The ATE parameter \jc{cannot, therefore,} be estimated \jccc{without making additional causal assumptions}. Estimation methods must take account of the different potential sources of bias, for instance, the confounding created by characteristics imbalances between exposure groups \citep{greenland2001}. In the case of antihypertensive medication, several factors such as gender, age, or level of physical activity, could influence their prescription and the blood pressure outcome simultaneously \citep{chang2003}. It may be for example that the group treated with antihypertensives is older and more sedentary than the one not receiving the \jccc{active} exposure, which may create differences in the mean blood pressure of the two groups independently of the treatment received. 

We hereby focus on a longitudinal setting, i.e., the ATE is estimated using repeated observations of the exposure and outcome from the same sample over an extended period. Longitudinal studies can give us a great deal of information on causal effects, as they can help us learn about how processes evolve over time and study how they affect each other. \jc{One drawback of these studies, however, is that their features} can create additional bias \jc{in the} causal analysis, such as selection bias that can be caused by irregular visits of patients \citep{pullenayegum2016}. Depending on their characteristics, patients are not always observed on a regular basis \citep{lokku2020}. For example, suppose we wish to compare the outcomes of people who have taken antihypertensives and those who \jc{have not}. \jc{We may find} that blood pressure measurements are more available for those who visit their doctor \jc{more frequently and, e.g., suffer some chronic disease}. \cite{coulombe2021} proposed an estimation method for causal effects that addresses irregular visits and confounding, but it focused on the acute causal effect of a binary exposure, i.e., the effect of going from not being treated to being treated at time $t$ on the outcome measured at the same time. \cite{pullenayegum2023} introduced in 2023 a joint model for potential outcomes and visit indicators to estimate the (also acute) causal effect of a binary exposure on an outcome in the presence of irregular visits explained by unobserved variables, using random effects to explain these unobserved dependencies. Then, in 2024, \cite{coulombe2024} improved the estimator proposed in \cite{coulombe2021} by deriving an estimator that is multiply robust to the misspecification of the visits or exposure models, always in a binary exposure setting and for an acute effect. 

None of these approaches has focused on a cumulative exposure effect. To fill this gap, we propose a method for \jc{consistent} estimation of the causal effect of a continuous exposure representing a cumulative dose, i.e., we consider a cumulative effect rather than an acute one, on a continuous outcome. Our method addresses confounding and irregular visits. Since the exposure we are interested in \jc{is} not binary, we define our causal parameter of interest as the causal effect of a one-unit increase in cumulative exposure \jccc{on the outcome}. We use the terms exposure and dose interchangeably in this work. \textcolor{black}{We assess different parametric distributions for the exposure (normal, Poisson, gamma, negative binomial). We also assess for the first time an extension of fine stratification weights \citep{desai2017propensity} to inverse intensity of visit (IIV) weights \citep{lin2004} in an attempt to reduce the resulting weighted estimator's variance.} The theory of generalized estimating equations is used to derive the proposed Inverse Density Exposure and Monitoring estimator (IDEM) estimator and its asymptotic variance. In Section \ref{sectionMethode}, the notation, causal estimand, causal assumptions, weights used \jc{in the analysis}, and proposed estimator are presented. The estimator's empirical bias and variance are then evaluated and compared to those of other, more naive estimators in simulation studies in Section \ref{section_simulations} and in an application to the {\tt{R}} {\tt{Phenobarb}} dataset in Section \ref{sectionApplication}. Finally, we conclude with a discussion in Section \ref{sectionDiscussion}.

\section{Methods}\label{sectionMethode}

\subsection{Notations}
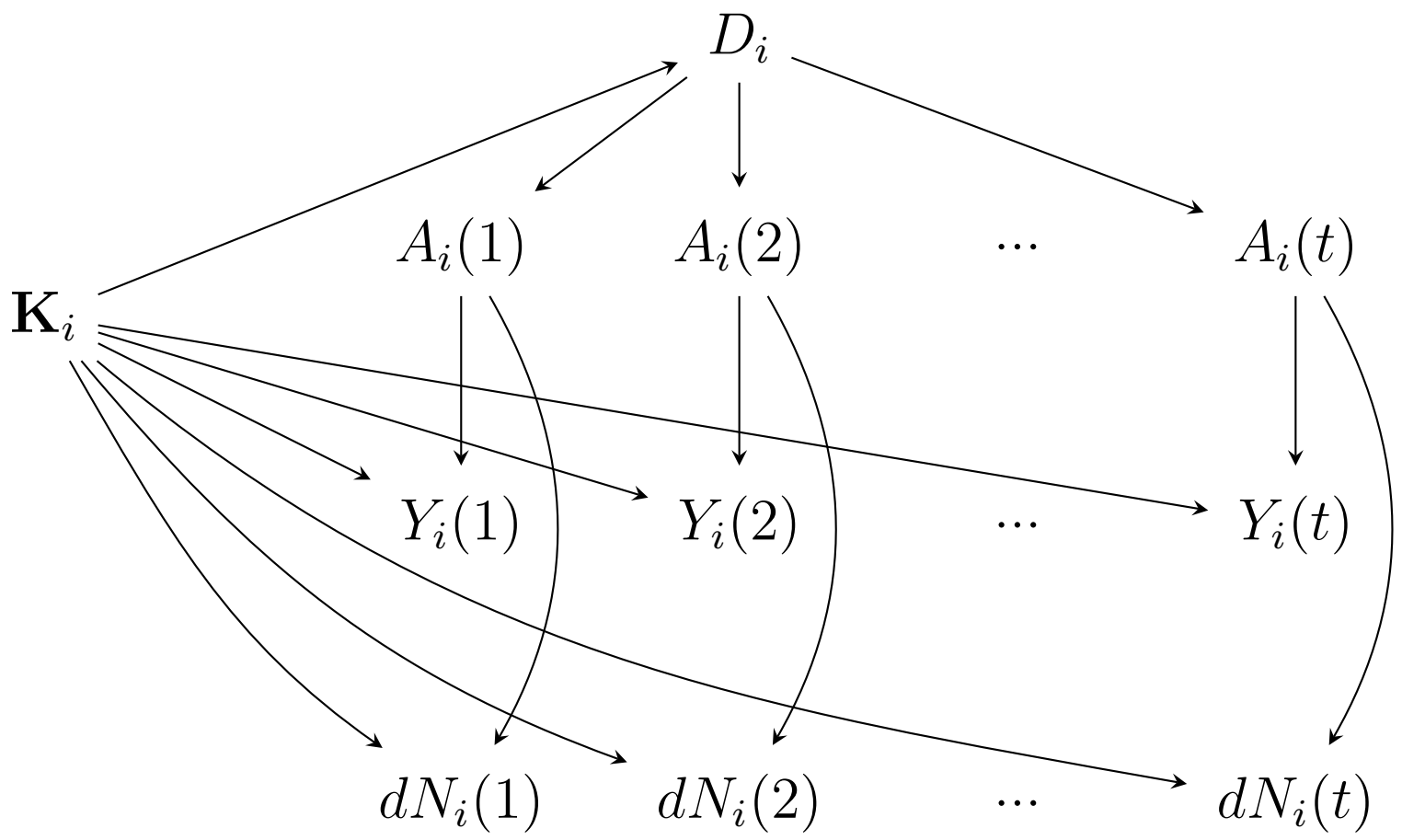
\begin{figure}[hbt!]
\begin{center}
\caption{DAG of a longitudinal study with initial dose $D_i$, cumulative exposure $A_i(t)$, outcome $Y_i(t)$, visit indicator $dN_i(t)$, its predictors $\mathbf{V}_i(t)=\{\mathbf{K}_i, A_i(t)\}$, and \jccc{time-}fixed confounders $\mathbf{K}_i$}
\begin{tikzpicture}[%
->,
shorten >=2pt,
>=stealth,
node distance=1cm,
pil/.style={
->,
thick,
shorten =2pt,}
]
\node(1) at (1,0.5) {$D_i$}; 
\node(3) at (-1, -1){$A_i(1)$};
\node(4) at (1, -1){$A_i(2)$};
\node(5) at (-1,-3){$Y_i(1)$};
\node(6) at (1,-3){$Y_i(2)$};
\node(7) at (-4,-1.5) {$\mathbf{K}_i$};
\node(8) at (-1,-5){$dN_i(1)$};
\node(9) at (1,-5){$dN_i(2)$};
\node(10) at (3,-1){...};
\node(11) at (3,-3){...};
\node(12) at (3,-5){...};
\node(13) at (5,-1){$A_i(t)$};
\node(14) at (5,-3){$Y_i(t)$};
\node(15) at (5,-5){$dN_i(t)$};

\draw[->] (7) to (1);
\draw[->] (7) to (5);
\draw[->] (7) to (6);
\draw[->] (7) to(14);
\draw[->] (1) to (3);
\draw[->] (1) to (4);
\draw[->] (3) to (5);
\draw[->] (4) to (6);
\draw[->] (1) to (13);
\draw[->] (13) to (14);
\draw[->] (7) to [out=300, in = 145] (8);
\draw[->] (7) to [out=310, in = 160] (9);
\draw[->] (7) to [out=320, in = 170] (15);
\draw[->, bend left = 30] (3) to (8);
\draw[->, bend left = 30] (4) to (9);
\draw[->, bend left = 30] (13) to (15);
\end{tikzpicture}
\label{DAG_IDEM}
\end{center}
\end{figure}

We assume a setting with a sample size $n$, $i$ indicating the individual's index and time $t \in [0,\tau]$ where $\tau$ is the maximum follow-up time \jc{across our sample}. Let $D_i$ be the dose prescribed \textcolor{black}{at baseline} for individual $i$ \jccc{(e.g., the doctor prescribes 30 days of usage of a medication)} and $A_i(t)$ the cumulative exposure up to time $t$, \jc{i.e., the amount of $D_i$ that has been received by time $t$}. Both $D_i$ and $A_i(t)$ \textcolor{black}{only take positive values and they are considered either} continuous \textcolor{black}{(e.g., a quantity in milliliters) or taking integer values (e.g., a number of days)}. More generally, if $D_i = d$ and \jc{that} the exposures administered at each time unit (e.g., days) are of one unit \jc{of dosage (e.g., 1 ml)}, the exposures $A_i(1), A_i(2), \ldots ,A_i(d)$ are $1, 2, \ldots, d$\jc{,} respectively. For times greater than $t = d$, exposures remain fixed at the dose \jc{$d$ prescribed at baseline}, indicating that \jc{additional} exposure ceases to be \jc{cumulated}. \jc{In summary,} $A_i(t)$ \jc{is defined}
as $A_i(t) = I(D_i \leq t)D_i+I(D_i>t)t$. The outcome for patient $i$ at time $t$ is denoted by $Y_i(t)$ and $N_i(t)$ is the counting process for observations times of the outcome between times 0 and $t$. The indicator of visit $dN_i(t)$ equals \jccc{to 1 if an outcome is observed at time $t$ in individual $i$ (and corresponds to a jump in the counting process at that time) and to 0 otherwise with no jump}. Let $\mathbf{V}_i(t)$ be the predictors of visit at time $t$. We use bold notation to represent vectors and matrices. The \jc{set} $\mathbf{K}_i$ \jc{contains} all the potential
\jc{baseline} confounders \jc{of the relationship between $D_i$ and $Y_i(t)$}. Figure \ref{DAG_IDEM} depicts in a directed acyclic graph (DAG) the relationships across variables assumed in our setting. Here, $\mathbf{V}_i(t) = \{\mathbf{K}_i, A_i(t)\}$. We assume that all variables, with the exception of $Y_i(t)$, are available at all follow-up times \jccc{$t \in [0,\tau]$. }

\subsection{Causal Estimand}\label{causalestimand}

We are interested in estimating the causal effect of a cumulative exposure on a continuous outcome. We use a framework based on potential outcomes to define our estimand \citep{rubin1974,neyman1923}. Let $Y_i^a(t)$ be the potential outcome for individual $i$ at time $t$ under exposure $A_i(t)=a$. We assume that the marginal structural model (MSM) for the potential outcome is given by $\text{E}\left[Y^{a}(t)\right]= \beta_0 + \beta_1a$. In this model, $\beta_1$ is the ATE, \jc{our estimand} of interest. It can be rewritten as $\beta_1=\text{E}\left[Y^{a+1}(t) - Y^{a}(t) \right]$, \jc{which corresponds to the effect on the outcome} of an increase of one unit of exposure \jc{(i.e., day of dosage)}. The MSM, as parameterized, \textcolor{black}{allows one to estimate a fixed causal effect, i.e., one that does not vary over time. It may be that the true effect varies in time, but the model can be used to estimate a pooled (constant) effect.}

\jc{In} randomized studies, the ATE can be estimated by taking the difference in mean outcomes of patients who received exposures $A_i(t)=a+1$ and $A_i(t)=a$. For observational studies, a setting where exposures are not prescribed randomly \jc{and patients in the different exposure groups have (on average) different features \jccc{to start with}}, we \jc{cannot} use this method. Moreover, \jccc{as discussed earlier,} irregular visits could lead to additional \textcolor{black}{selection} bias \jc{in} the analysis. Therefore, to consistently estimate \jc{functions of the} potential outcomes, we need additional causal assumptions.

\subsection{Causal Assumptions}\label{Assumptions}
To obtain a consistent estimator \jc{for} the causal effect of interest, in our longitudinal setting with irregular visits, six causal assumptions \jccc{inspired} from \cite{coulombe2021} but adapted to continuous exposures are required. In particular, we \jc{adjust for confounding of the continuous exposure's effect} by modeling the probability of exposure using two density functions\jc{: a marginal} density $f_{D_i}(d|\alpha^*, {\sigma^*}^2)$ and \jc{a conditional density} $f_{D_i|\mathbf{K}_i}(d|\alpha(\mathbf{k}); \sigma^2)$. \textcolor{black}{We use a parametric model to model the dose $D_i.$} For example, \textcolor{black}{a user of our approach could assume that $D_i$ is normally distributed, and model the mean $\alpha$ as a function of confounders and estimate the variance ${\sigma}^2$ to obtain a fitted density as a function of confounders.} If the prescribed dose only takes discrete values, one could also use a distribution such as Poisson, \textcolor{black}{especially if the dose histogram is more similar to the shape of a Poisson distribution}. \jccc{More details follow about these distributions in a later section. We further assume:}

\begin{enumerate}
    \item Conditional exchangeability, i.e. $\forall$ $i \in$ $\{1, \ldots, n\}$, $\forall$ $d \in \mathbb{R}$ and $\forall$ $t \in$ $[0,\tau]$,\\
       $ Y_i^d(t) \perp D_i|\mathbf{K}_i $
    \item Conditional independence of the visit indicator, i.e. $\forall$ $i \in$ $\{1,\ldots, n\}$ and $\forall$ $t \in$ $[0,\tau]$,
       $ Y_i(t) \perp dN_i(t)|\mathbf{V}_i(t)$
    \item Positivity of exposure, i.e.  $\forall$ $i \in$ $\{1,\ldots, n\}$, $\forall$ $d \in \mathbb R$ and $\forall$ $\mathbf{k}$ such that $\text{P}(\mathbf{K}_i=\mathbf{k}) > 0 $ or $f_{\mathbf{K}_i}(\mathbf{k})>0$,
    $f_{D_i}(d| {\alpha^*}, {\sigma^*}^2),f_{D_i|\mathbf{K}_i}(d|  \alpha(\mathbf{k}); \sigma^2)> 0$
    \item Positivity of visits, i.e. $\forall$ $i \in$ $\{1,\ldots, n\}$ and $\forall$ $t \in$ $[0,\tau]$,
        $\text{E}\left[dN_i(t)|\mathbf V_i(t);\boldsymbol{\gamma}\right] > 0$ \jccc{for a correctly specified parametric visit model $\text{E}\left[dN_i(t)|\mathbf V_i(t);\boldsymbol{\gamma}\right]$}
    \item Consistency, i.e. $\forall$ $i \in$ $\{1,\ldots, n\}$ and $\forall$ $t \in$ $[0,\tau]$,
        $Y_i(t) = \text{I}[A_i(t)=a]Y_{i}^a(t)$

    \item No interference, i.e. the treatment assigned to individual $i$ at time $t$, $A_i(t)$ does not have an effect on the potential outcome of individual $j$, $Y_j^d(t)$ at all time points.
\end{enumerate}
\noindent
The assumption of conditional exchangeability means that, conditional on the confounders, the prescribed exposure $D_i$ is independent of all potential outcomes. In other words, by conditioning on the confounders, we \jc{obtain an artificial study design similar to that of} a randomized study. We \jc{can} then compare the mean outcomes of the exposure groups within the strata of these factors \textcolor{black}{to obtain statistically consistent} \jc{estimators} \textcolor{black}{for our ATE}. Similarly, conditional independence \jccc{of the visit indicator} implies that, conditional on its predictors, the visit indicator is independent of the outcome. Positivity of exposure means that for any exposure $D_i = d$, the probability for a patient $i$
of receiving this exposure \jc{cannot} be zero. The positivity of visits assumption is similar. \jccc{In this work, we posit that the} proportional rate model \jccc{is a correct model for the visit indicator and use that model}. Visit modeling will be further discussed in Section \ref{SectionIIV}.  Finally, the consistency \jc{assumption} implies that the observed outcome corresponds to the potential outcome \jc{under} the cumulative exposure actually received.

\subsection{Inverse Density of Treatment Weighting}\label{SectionIDT}
The presence of confounders can \textcolor{black}{lead to estimators that are not consistent (i.e., do not converge to the true ATE)}. Several methods for estimating the ATE in the presence of confounding have been proposed. For example, it is possible to adjust a regression of the outcome conditional on exposure and confounding factors and extract the exposure coefficient as an estimate of the ATE, but this approach will only consistently estimate the ATE if there is no interaction between confounding factors and exposure in the model for the outcome, which is limiting, for example, see \cite{imbens2004}. The g-formula can also be used in combination with a model for the outcome. However, the derivation of an asymptotic variance formula for this estimator, in longitudinal settings, is complex, and its variance is generally estimated using bootstrap (see, for example, \cite{clouth2025, hiu2025}). Finally, the inverse probability (or density) weighting is a method that derives weights that can be \jc{incorporated into the} estimation equations for the ATE. This \jc{last} method will be used in this work, since it can easily be combined with IIV weighting, which will be presented in Section \ref{SectionIIV}. In addition, it will be possible to provide a sketch-proof of the asymptotic distribution for the resulting estimator. \\

Inverse probability of treatment (IPT) weights have first been proposed for studies \jc{with a binary exposure} \citep{horvitz1952, rosenbaum1983}, however \cite{robins2000} discussed extensions to other types of exposures. In our setting depicted in Figure \ref{DAG_IDEM}, following \cite{robins2000} and using the causal assumptions presented in Section \ref{Assumptions}, we can use a linear regression of the outcome on the exposure with inverse density of treatment (IDT) weights to estimate the causal effect of a longitudinal exposure on an outcome of interest. The IDT weights are functions of the confounding variables $\mathbf{K}_i$ and can be obtained by, e.g., fitting \jc{a} parametric model \jc{for} the initial dose $D_i$. To simplify the notation, \textcolor{black}{we use $\boldsymbol{\rho}$ as the vector of parameters for the parametric distribution assumed for dose, and $\boldsymbol{\theta}$ for the regression coefficients or $\theta^*$ for an intercept-only model sole coefficient. For example if $D_i|\mathbf{K}_i$ follows a normal distribution, then the dose is linearly regressed over confounders. The mean of the normal distribution then varies according to confounders and the estimated coefficients, and the IDT weights are given by}
\begin{align}
     \omega_{\text{IDT},i}(\boldsymbol{\rho},\boldsymbol{\rho}^* )=\omega_{\text{IDT},i}(\boldsymbol{\rho}(\boldsymbol{\theta}),\boldsymbol{\rho}^*(\theta^*) ) =  \frac{\text{I}\left(D_i=d\right)f_{D_i}(d|\boldsymbol{\rho}^*( \theta^*))}{f_{D_i|\mathbf{K}_i}(d|\mathbf{k};\boldsymbol{\rho}(\boldsymbol{\theta}))} \label{poidsIDT}.
\end{align}
\noindent
In \eqref{poidsIDT}, $f_{D_i}(d|\boldsymbol{\rho}^*)$ is added to the numerator to obtain a stabilized weight. Stabilizing the weights is recommended in order to obtain a smaller variance for the corresponding estimator \citep{robins2000}. \textcolor{black}{When focusing on the normal distribution, the coefficients $\boldsymbol{\rho}$ or $\boldsymbol{\rho}^*$ are the mean and variance. After fitting a regression model for the dose, the variance still requires estimation; it can be estimated by taking the empirical variance of the regression residuals \citep{robins2000}.}

When the prescribed dose $D_i$ takes continuous values \textcolor{black}{and  the distribution is relatively symmetric, the normal distribution is a natural choice of model. If the dose distribution has a shape closer to that of a Poisson, one could instead use a Poisson distribution for $f_{D_i|\mathbf{K}_i}(d|\mathbf{k};\boldsymbol{\rho})$ and $f_{D_i}(d|\rho^*)$, again regressing the dose on the confounders using a Poisson regression to obtain estimates of parameters $\boldsymbol{\theta}$ and then evaluating the Poisson density at its patient-dependent mean.}


It is important to note that in our setting, the weights are a function of the densities of the initial prescribed dose $D_i$, not of the cumulative exposures $A_i(t)$. This is appropriate because, according to our DAG in Figure 1, the confounding variables $\mathbf{K}_i$ do not depend \jc{on} time $t$ and, most importantly, they \jc{cause} the exposure \jc{only} through the variable $D_i$. All the paths, e.g., ($A_i(1) \leftarrow D_i \leftarrow \mathbf{K}_i \rightarrow Y_i(1), A_i(2) \leftarrow D_i \leftarrow \mathbf{K}_i \rightarrow Y_i(2), \ldots$) pass through $D_i$. Therefore, an adjustment for confounders by modeling $D_i$ as a function of the confounders is appropriate to block the backdoor paths between the cumulative exposures and the outcomes, rather than modeling $A_i(t)$. \jc{If} confounding factors instead var\jc{ied} over time, one should check for \jc{additional open} path\jc{s} between the confounders and the cumulative exposure, and whether the analysis must be adjusted for time-varying confounding. This setting is not considered in this work.

\subsection{Inverse Intensity of Visits Weighting}\label{SectionIIV}

An important issue to consider when using longitudinal data for
causal analysis is the presence of irregularly observed data, or irregular visits. In their paper, \cite{coulombe2021} empirically showed that this can lead to non-consistent estimates of the ATE. In this section, we \jccc{review IIV weighting as an adjustment method for irregular} observation of the outcome. To be consistent with the literature on irregular visits \citep{lin2001, buzkova2009, coulombe2021, pullenayegum2023, coulombe2024}, we assume that time is continuous and that visits (and therefore the measurement of the outcome) can occur at any time on a continuous scale. In the simulation studies in Section \ref{section_simulations}, to be coherent with the literature and to simplify the simulations, discrete times (and a fine time grid) are used instead, to emulate continuous time. \\

The IIVW originate from \cite{lin2004} who were interested in evaluating the association between an irregularly observed outcome and covariates, in longitudinal data where the outcome was irregularly observed. They proposed IIV weighting to readjust imbalances, at each time $t$, between patients who visited (and had their outcome observed) and others, and to make covariates independent of visiting status at each time $t$. These weights, further incorporated into weighted least squares equations, artificially create a population where everyone is observed at times when there is at least one patient observed. \cite{lin2004} defined the IIV weight\jc{s} as the inverse intensity of visiting conditional on visit predictors. Under a semiparametric visit model with parameters $\boldsymbol{\gamma}$, this leads to the weights:  

\begin{align}
    \omega_{IIV,i}(t;\boldsymbol{\gamma}) = \frac{1}{\text{E}\left[dN_i(t)|\mathbf V_i(t);\boldsymbol{\gamma}\right]} \label{poidsIIV}
\end{align}
\noindent
A proportional rate model is often used to model the visit rate $\text{E}\left[dN_i(t)|\mathbf{V}_i(t), \boldsymbol{\gamma}\right]$. This model \jccc{assumes that} 

\begin{align}
    \text{E}\left[dN_i(t)|\mathbf V_i(t);\boldsymbol{\gamma}\right] =\xi_i(t)\text{exp}\left[\mathbf{V}_i(t)^\intercal\boldsymbol{\gamma}\right]d\Lambda_0(t),  
\end{align}
where $\xi_i(t)$ is the indicator for individual $i$ of \jc{not having their follow-up time censored} \jc{by} time $t$. The function
$\Lambda_0(t)$ is an arbitrary increasing function representing the cumulative baseline rate of visits,
i.e. before adding the effect of variables $\mathbf V_i(t)$ \citep{lin2001}. \cite{buzkova2009} discussed how we can avoid estimating that rate. Intuitively, here, we are interested in breaking the dependence between covariates and visits, such that the baseline rate is not required. Therefore, it is omitted from the IIV weights estimation. The
$\boldsymbol{\gamma}$ parameters can be estimated using the {\tt{coxph}} function from the {\tt{Survival}} package in {\tt{R}}
using a dataset where each row represents a unit of time, or
using a data structure sometimes called a counting process where each row is
associated to a time interval where a visit occurs and where visit predictors $\mathbf V_i(t)$ do not change. It is important to note that in order for the \jccc{IIV} weights to correctly adjust for the imbalance in $\mathbf V_i(t)$  characteristics between times when there is a visit and times when there is not, the model used for $\text{E}\left[dN_i(t)|\mathbf{V}_i(t); \boldsymbol{\gamma}\right]$ must be correctly specified, i.e., the $\mathbf V_i(t)$  variables must be included in the model in the right format, all $\mathbf V_i(t)$ variables leading to conditional independence must be included, and the proportional rate model must be correct for visits.
 
\cite{coulombe2021} used the IIV weights in a causal inference setting where outcomes are observed irregularly. They used the weights $\omega_{IIV,i}(t;\boldsymbol{\gamma})$ to estimate the causal effect of an acute binary exposure on a continuous outcome from repeatedly measured outcomes. Their estimator also uses IPT weights to account for confounding, making it doubly weighted. No estimator has been proposed to address cumulative exposures in similar settings.
\subsection{Novel Estimator}\label{sectionIDEM}

To estimate the causal effect of a cumulative exposure on an outcome in longitudinal studies prone to confounding and irregular visits of the outcome, we propose the IDEM estimator, or Inverse Density Exposure and Monitoring estimator. This estimator \jccc{can be obtained by fitting a weighted least squares regression that incorporates both the IDT and IIV weights discussed earlier } (\ref{poidsIDT},\ref{poidsIIV}). The analytical form of the IDEM estimator is obtained by solving the following  estimating equation\jc{s} for $\boldsymbol{  \beta_{\text{IDEM}}}:$ 
\begin{align*}
    \sum_{i=1}^n\int_0^\tau \mathbf{A}_i(t) \omega_{\text{IDT},i}(\boldsymbol{\rho},\boldsymbol{\rho}^* )\omega_{\text{IIV},i}(t;\boldsymbol{\gamma})\left[Y_i(t)-\boldsymbol{ \beta_{\text{IDEM}}}^\intercal\mathbf{A}_i(t)\right]dN_i(t) = \mathbf{0},
\end{align*}
which \jccc{leads to the closed-form estimator}
     \begin{align}
 \boldsymbol{\hat \beta_{\text{IDEM}}} = &\left[\sum_{i=1}^n\int_0^\tau \omega_{\text{IDT},i}(\boldsymbol{\rho},\boldsymbol{\rho}^* )\omega_{\text{IIV},i}(t;\boldsymbol{\gamma})\mathbf{A}_i(t) \mathbf{A}_i(t)^\intercal dN_i(t)\right]^{-1} \nonumber\\
 &\hspace{2cm} \sum_{i=1}^n\int_0^\tau   \omega_{\text{IDT},i}(\boldsymbol{\rho},\boldsymbol{\rho}^* )\omega_{\text{IIV},i}(t;\boldsymbol{\gamma})\mathbf{A}_i(t) Y_i(t)dN_i(t) \label{beta_IDEM},
\end{align}
where
    $ \omega_{\text{IDT},i}(\boldsymbol{\rho},\boldsymbol{\rho}^* )$ and
    $\omega_{\text{IIV},i}(t, \boldsymbol{\gamma})$ are the IDT and IIV weights, 
    $\boldsymbol{\hat \beta_{\text{IDEM}}} = \begin{pmatrix}
    \hat \beta_0 & \hat \beta_1
    \end{pmatrix}^\intercal$ and 
    $\mathbf{A}_i(t) = \begin{pmatrix}
    1 & A_i(t)
    \end{pmatrix}^\intercal$. \\

Since several parameters are unknown in equation \ref{beta_IDEM}, the estimation of $\boldsymbol{\beta_{\text{IDEM}}}$ can be separated in two steps. The first step consists of estimating the parameters of the nuisance models in both weights.
For example, a normal distribution can be used to model the \jc{initial dose, leading to} the IDT weights, and a proportional rate model for the \jc{visits, leading to} IIV weights, if these models are appropriate.
This yields estimates for the parameters $\boldsymbol{\rho}(\boldsymbol{\theta})$, $\boldsymbol{\rho}^*(\theta^*)$ and $\boldsymbol{\gamma}$. Next, these estimates are replaced in \eqref{beta_IDEM} and
the causal effect can be solved for.

Those two steps, estimation of nuisance parameters and estimation of main parameters, should be considered when evaluating the
variance of the final estimator for the causal effect. The properties of two-step estimators \citep{newey1994} can be used to obtain the asymptotic distribution of the resulting estimator. For a two-step semiparametric estimator $\boldsymbol{\hat \beta_{\text{IDEM}}}$ and a vector of true parameters $\boldsymbol{\beta_*}$, Newey and McFadden showed that \jccc{under a set of regularity conditions mentioned in Appendix \ref{Appendix},}
\begin{align}
    \sqrt{n}\left(\boldsymbol{\hat \beta_{\text{IDEM}}}-\boldsymbol{\beta_*}\right) \xrightarrow{d}  \mathcal{N}\left(\mathbf0,\boldsymbol \Sigma\right),
\end{align} where the covariance matrix is \\ $\boldsymbol{\Sigma} = \mathbf{G}_\beta^{-1} \text{E}\{[\mathbf{g}(\mathbf{o};\boldsymbol{\beta_*},\boldsymbol{\phi_*})-\mathbf{G}_\phi\mathbf{M}^{-1}\mathbf{m}(\mathbf{o};\boldsymbol{\phi_*})][\mathbf{g}(\mathbf{o};\boldsymbol{\beta_*},\boldsymbol{\phi_*})- \mathbf{G}_\phi\mathbf{M}^{-1}\mathbf{m}(\mathbf{o};\boldsymbol{\phi_*})]^\intercal\}\mathbf{G}_\beta^{-1}$, \\ with $\mathbf{G}_\beta = \text{E}\left[\nabla_\beta\mathbf{g}(\mathbf{o};\boldsymbol{\beta_*},\boldsymbol{\phi_*})\right]$, $\mathbf{G}_\phi = \text{E}\left[\nabla_\phi\mathbf{g}(\mathbf{o};\boldsymbol{\beta_*},\boldsymbol{\phi_*})\right]$ and $\mathbf{M}= \text{E}\left[\nabla_\phi\mathbf{m}(\mathbf{o};\boldsymbol{\phi_*})\right]$. The terms $\mathbf{g}(\mathbf{o};\boldsymbol{\beta_*},\boldsymbol{\phi_*})$ and $\mathbf{m}(\mathbf{o};\boldsymbol{\phi_*})$ are respectively the estimating equations for the parameters of interest $\boldsymbol{\beta}_*$ and the nuisance parameters $\boldsymbol{\phi}_* = \begin{pmatrix}
    \boldsymbol{\rho}_* & \boldsymbol{\gamma}_*
\end{pmatrix}$. The term $\mathbf{o}$ represents the data at all times, where data at time $t$ are $\mathbf{o}_i(t)= \{D_i, A_i(t), Y_i(t), dN_i(t), \textbf{K}_i, \textbf{V}_i(t)\}$. The symbols $\nabla_\beta$ and $\nabla_\psi$ indicate derivatives with respect to $\boldsymbol{\beta}$ and $\boldsymbol{\psi}$, respectively.  Appendix \ref{Appendix} presents a sketch proof of the asymptotic distribution of $\boldsymbol{\hat \beta_{\text{IDEM}}}$. The R package \texttt{geex} can be used to obtain the corresponding variance estimates \citep{saul2020calculus}.

\section{Simulation Study}\label{section_simulations}

To evaluate the performance of the IDEM estimator, we performed a large simulation study which covered four different scenarios of confounding and irregular visits. We compared the empirical bias and variance of the IDEM estimator to those of least squares estimators (OLS), an IDT estimator consisting of an \jc{IDT-weighted} least squares estimator, and an IIV estimator consisting of an \jc{IIV-weighted}
least squares estimator.
The estimand of interest is the ATE of a \textcolor{black}{one-unit increase in} cumulative exposure at any time $t$ on the outcome, as discussed in Section \ref{causalestimand}. 

 
For the OLS, two different outcome models were considered: one with only the cumulative exposure, and one that also included the confounders (called \textit{adjusted} OLS in Figures \ref{sim_500} and \ref{sim_1000}). We further compared the performance of different versions of the IDEM estimator incorporating different types of IDT and IIV weights. For instance, in addition to the standard approach in which IDT and IIV were modeled correctly, we evaluated the IDEM estimator when the IIV weights were well-specified but truncated at the 97.5th or at the 99th percentiles above (IDEM with 0–97.5 truncated IIV and IDEM with 0–99 truncated IIV in Figures \ref{sim_500} and \ref{sim_1000}) \citep{tompkins2025flexible}. \textcolor{black}{We also assessed a new, non-parametric IIV weighting approach based on fine stratification weights (FSW) \citep{desai2017propensity}. The FSW approach has originally been proposed to replace IPT weights but has never been used in an irregular visits setting. An advantage of such approach is that the final inverse weights do not rely directly on the model assumed for the conditional visit intensity; that modeled intensity is only used to separate, at each time $t$, the individuals in different categories of intensity (we hereby use percentiles to create categories). Then, at each time and for each category of intensity, a final non-parametric IIV weight is obtained by computing the proportion of patients who did visit at time $t$ (stabilizer), divided by the proportion of patients who visited at time $t$ but only within the assigned percentile-based intensity category. Our goal with this approach was to assess whether the IDEM's variance could be reduced, by using weights that relied less on the intensity model extrapolation. We assessed stratifying the intensity in 20 or 500 strata} (IDEM with 20 str. FSW-IIV and IDEM with 500 str. FSW-IIV in Figures \ref{sim_500} and \ref{sim_1000}). Finally, we assessed the performance of IDEM when the IDT weights are misspecified. For this scenario, we fitted a gamma distribution for the weights when the exposure was simulated using a normal distribution, and used a negative binomial when the true exposure was Poisson. For all distributions and corresponding regression models used to compute IDT weights, the parameter estimates were obtained using the {\tt{predict}} and {\tt{glm} R} functions. 

Eight simulation studies were performed consisting of the combination of our four different scenarios and two different sample sizes, $n \in \{500,1000\}$. In each study, 1000 simulations were performed. Features of the studies are summarized in Table \ref{tab:scenarios}. Corresponding R codes are available in the supplementary materials. The data generating mechanisms are inspired by \cite{coulombe2021}, but extended to a context where the exposure is distributed according to normal and Poisson distributions. In all scenarios, patient follow-up was generated as 200 potential measurement times ($t = 1,\ldots,200$). As mentioned in Section \ref{SectionIIV}, and in line with the literature on irregular visits, we used a data generating mechanism with discrete time points, which simplifies the generation of visit times in our context where the visit rate varies over time as a function of time-varying patient characteristics. 
For each patient, three time-fixed confounders were \jc{generated as} $K_{1i} \sim \mathcal{N}(5,1^2), \text{  } K_{2i} \sim \text{Bernoulli}(0.55), \text{  } K_{3i} \sim \mathcal{N}(100,5^2)$. In the first and second scenario, the initial prescribed dose was simulated as a normal variable depending on confounders $D_i \sim \mathcal{N}(\mu_i,15^2)$, where $\mu_i$ differs between scenarios ($\mu_i = 150 + 1.5K_{1i} -2K_{2i} -0.8K_{3i}$ and $\mu_i = 120 + K_{1i} -  K_{2i} - 0.4K_{3i}$). $D_i$ was generated in a way as to minimize the number of negative values. However, if a simulation resulted in the generation of unrealistic (negative) doses, these values were corrected to zero. In the third and fourth scenarios, $D_i$ was generated following a Poisson distribution with mean $\lambda_i$ varying between the two scenarios ($\lambda_i = \text{exp}\left(-0.6 - K_{1i} +0.4K_{2i} +0.1K_{3i}\right)$ and $\lambda_i = \text{exp}\left(5.9 + 0.5K_{1i} -  0.5K_{2i} - 0.04K_{3i}\right)$). For each time $t$, a cumulative exposure variable was defined as $A_i(t) = I(D_i>t)t  + I(D_i\leq t)D_i$. Across all scenarios, a time-varying mediator $Z_i(t)$ conditional on exposure $A_i(t)$ was also generated: $ Z_i(t)|A_i(t) \leq 90 \sim \mathcal{N}(4,4), \text{  }Z_i(t)|A_i(t) > 90 \sim \mathcal{N}(2,1)$. The outcome of individual $i$ at time $t$ was simulated as $Y_i(t) = 2+1.4A_i(t)+K_{1i} + 0.25K_{2i} - 2K_{3i} +3\left\{Z_i(t)-\text{E}\left[Z_i(t)|A_i(t)\right]\right\} + \epsilon_i(t)$, where $\epsilon_i(t) \sim \mathcal{N}(\phi_i,0.1^2)$ \jc{and} $\phi_i\sim\mathcal{N}(0,0.2^2)$. \textcolor{black}{Note that, under this model, the true ATE is given by 1.4}. Finally, the outcome observation indicator $dN_i(t)$ \jc{was} generated in order to emulate a non-homogeneous Poisson process with a rate that varies \jc{as a function of} patient characteristics. \jc{Given that} the times are discrete \jc{in our setup}, we use\jc{d} an approach also used by \cite{coulombe2021} and \cite{pullenayegum2023} to generate each visit indicator from a
Bernoulli random variable with a probability of visiting equal to the non-homogeneous rate $\nu_i(t)$ (which was manually capped at 1). For the first and third scenarios, $ \nu_i(t)= \text{exp}\left[-3.5+0.05A_i(t) + 0.5Z_i(t)+0.1K_{1i}-0.5K_{2i}-0.05K_{3i}+2Q_i(t)\right]$, and for the second and fourth, $\nu_i(t) = \text{exp}\left[-3.5+0.01A_i(t)-1.2Z_i(t)+0.5K_{1i}+0.5K_{2i}+0.03K_{3i}\right.$\\$\left.-3Q_i(t)\right]$, where $Q_i(t) \sim \mathcal{N}(0.5,0.1^2)$ in both.

\begin{table}[h!]
    \centering
    \caption{Simulation study scenarios}
    \begin{tabular}{|c|c|c|}
    \hline
        Scenario & Initial dose distribution & Visit distribution \\
        \hline
         1& \makecell{$D_i \sim \mathcal{N}(\mu_i,15^2)$ with \\ $\mu_i = 150 + 1.5K_{1i} -2K_{2i} -0.8K_{3i}$} & \makecell{$dN_i(t) \sim \mathcal{B}(\nu_i(t))$ with\\ $\nu_i(t)= \text{exp}\left[-3.5+0.05A_i(t) + 0.5Z_i(t)\right.$\\$\left.+0.1K_{1i}-0.5K_{2i}-0.05K_{3i}+2Q_i(t)\right]$}\\
         \hline
         2& \makecell{$D_i \sim \mathcal{N}(\mu_i,15^2)$ with \\ $\mu_i = 120 + K_{1i} -  K_{2i} - 0.4K_{3i}$} & \makecell{$dN_i(t) \sim \mathcal{B}(\nu_i(t))$ with\\ $\nu_i(t) = \text{exp}\left[-3.5+0.01A_i(t)-1.2Z_i(t)\right.$\\$\left.+0.5K_{1i}+0.5K_{2i}+0.03K_{3i}-3Q_i(t)\right]$}\\
         \hline
         3& \makecell{$D_i \sim \text{Poisson}(\lambda_i)$ with \\ $\lambda_i = \text{exp}\left(-0.6 - K_{1i} +0.4K_{2i} +0.1K_{3i}\right)$} & \makecell{$dN_i(t) \sim \mathcal{B}(\nu_i(t))$ with\\ $\nu_i(t)= \text{exp}\left[-3.5+0.05A_i(t) + 0.5Z_i(t)\right.$\\$\left.+0.1K_{1i}-0.5K_{2i}-0.05K_{3i}+2Q_i(t)\right]$}\\
         \hline
         4& \makecell{$D_i \sim \text{Poisson}(\lambda_i)$ with \\ $\lambda_i = \text{exp}\left(5.9 + 0.5K_{1i} -  0.5K_{2i} - 0.04K_{3i}\right)$} & \makecell{$dN_i(t) \sim \mathcal{B}(\nu_i(t))$ with\\ $\nu_i(t) = \text{exp}\left[-3.5+0.01A_i(t)-1.2Z_i(t)\right.$\\$\left.+0.5K_{1i}+0.5K_{2i}+0.03K_{3i}-3Q_i(t)\right]$}\\
         \hline
    \end{tabular}
    \label{tab:scenarios}
\end{table}

\subsection{Results}
\begin{figure}[h!]
    \centering
    \caption{Comparison of OLS, IDT, IIV and IDEM estimators \jc{in the four data generating scenarios based on} 1000 simulations with sample size of 500}
\includegraphics[scale=0.68]{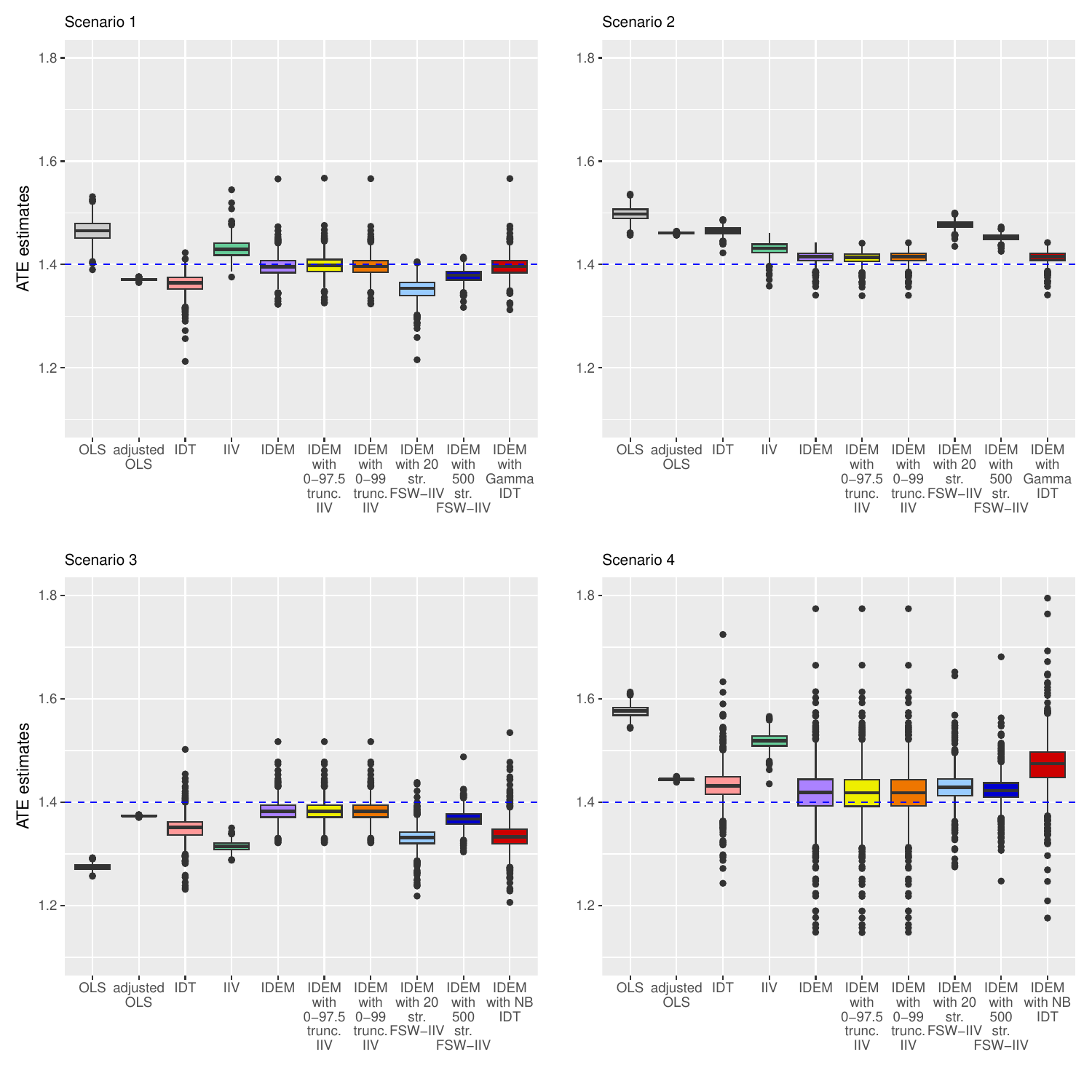}
    \label{sim_500}
\end{figure}

\begin{figure}[h!]
    \centering
    \caption{Comparison of OLS, IDT, IIV and IDEM estimators \jc{in the four data generating scenarios based on} 1000 simulations with sample size of 1000}
\includegraphics[scale=0.68]{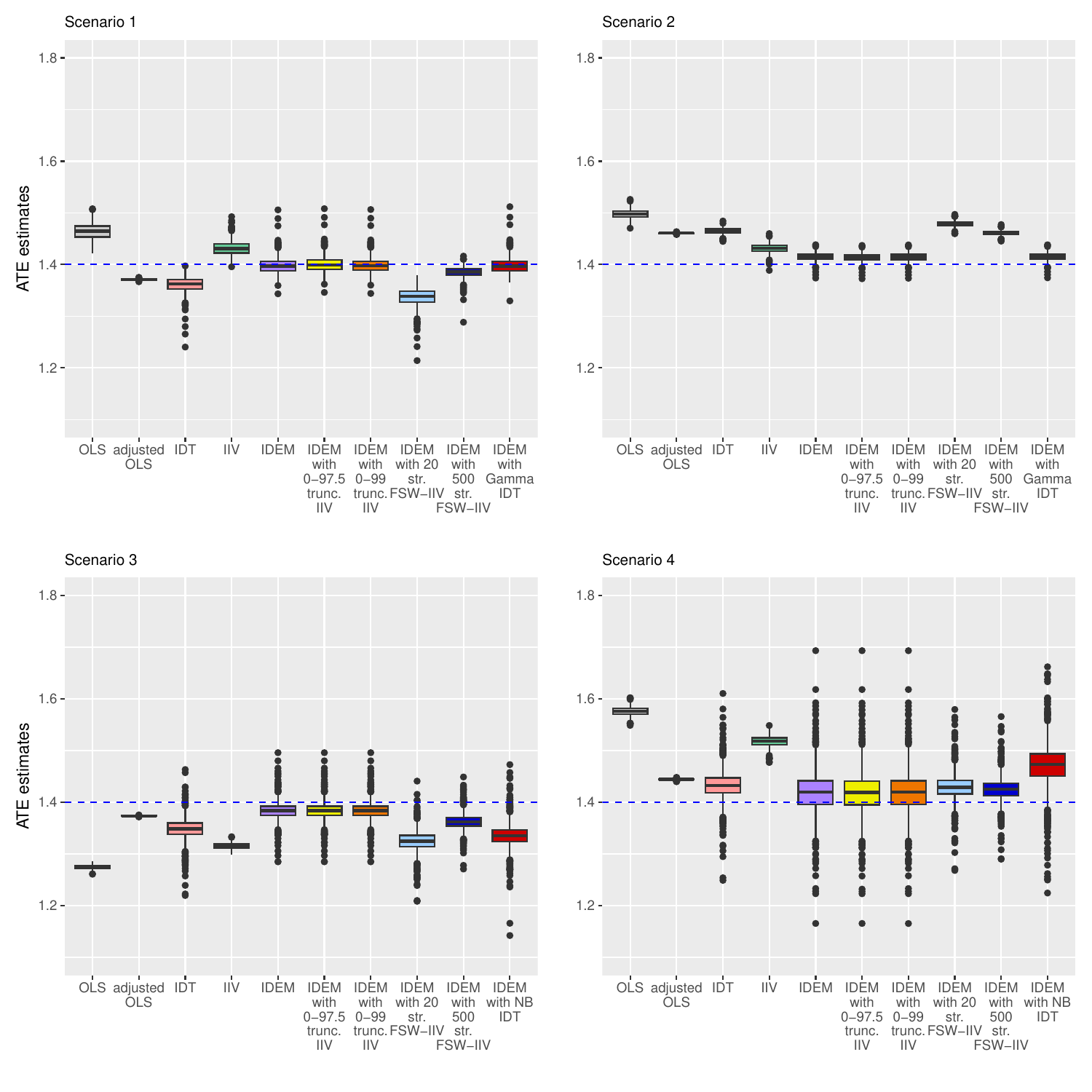}
    \label{sim_1000}
\end{figure}

Figures \ref{sim_500} and \ref{sim_1000} present the distributions of all estimators under sample sizes 500 and 1000, respectively. The true causal effect is represented by the dotted line. Across all scenarios, the empirical bias of OLS, IDT and IIV is larger than IDEM with well-specified parametric (regular and truncated) weights. The performance of confounders-adjusted OLS is similar to IDT and better than unadjusted OLS. When the initial dose distribution is normal, IDEM with misspecified (gamma) IDT weights still performs well, which is not the case when using negative binomial densities for an underlying Poisson distribution. When using FSW-based weights, the performance of IDEM varies: with 500 strata, its empirical bias is always smaller than IDT and IIV, except in Scenario 2, where IIV's performance is better. When using only 20 strata, the empirical bias is much higher. The performance of estimators in terms of empirical standard error (SE) varies. All estimators except the OLS require the estimation of parameters in their weights, which typically adds estimation variability. However, we have found no clear pattern in SE, except for the adjusted OLS that had the smallest SE across all scenarios, \textcolor{black}{and for the IDEM estimator using FSW for the IIV weights, which tended to be less variable than other IDEM versions, as expected, but at a slight cost in bias when using 500 strata}.   

\section{Application}\label{sectionApplication}

The (original) IDEM \jc{estimator has been} compared to the OLS, IDT and IIV estimators \jc{in} the causal analysis of the {\tt{Phenobarb}} dataset in the {\tt{MEMSS}} package of the {\tt{CRAN}} repository in {\tt{R}} \citep{pinheiro2000}. \jc{These} data were collected in the study of 59 newborns who received phenobarbital, a medication that is mainly used to treat epileptic convulsions \citep{bedard1984,donn1981,svenningsen1982}. \jc{The main goal of this study was to} analyze the pharmacokinetic characteristics of infants receiving this medication \citep{grasela1985}.  In the dataset, phenobarbital is administered several times to each patient, the first dose being the largest, followed by repeated doses a few hours later. In addition to the administered dose of phenobarbital (in $\mu$g/kg), which we treat as the exposure variable, the concentration of phenobarbital (in $\mu$g/L) found in a blood sample is also a variable measured repeatedly over time for each patient. This variable is our outcome of interest. 

In this application, we \jc{were} interested in estimating the causal effect of an increase of one unit of cumulative phenobarbital dose on its concentration in a blood sample. Three covariates measured at baseline were also available for all patients \jc{in the dataset}. The first \jc{is the} birth weight in kg. The second is the Agpar score, taking values from 1 to 10, and is an indicator of a newborn's neurological and cardiorespiratory status. A score of 0 to 3 is considered low, 4 to 6 moderately abnormal\jc{,} and 7 to 10 \jc{is considered} normal \citep{apgar2015}. The \jc{third} variable is a continuous variable indicating the time in hours since the start of monitoring (time=0). It is used to indicate when a dose of phenobarbital is administered or when a blood sample is taken (i.e., we know the times when these events occur). The measurement times \jc{take} decimal \jc{values}. The minimum time is 0.0 hour (or time=0, i.e., when the first dose is administered) and the maximum time is 389.80 hours. 

In general, dose administration and blood concentration measurement for phenobarbital are not performed at the same time. However, one can create a cumulative dose variable by taking the sum of all previous doses administered, such that the dosage exposure variable is available at all times, including those when our outcome, blood concentration, is measured. Covariates are only measured at the start of study, i.e., no covariates are updated later \jc{during} follow-up. For this reason, we assume that the
covariates only influence the first dose \jc{administered,} for all patients. We also assume that those variables influence the concentration of phenobarbital in the blood, which makes them confounding for the pathway \{Cumulative dose(time=t) $\leftarrow$ Dose(time=0) $\leftarrow$ Covariates $\rightarrow$ Concentration(time=t)\}. These covariates and cumulative doses are \jc{also considered to be predictive of the visits,} \jc{i.e., they affect the outcome observation}.

 Before conducting the causal analysis, a few modifications had to be carried out on the dataset. First, the Apgar score variable contained several categories and was treated as a continuous variable. Additional doses given within one hour of the first dose (time $\leq$ 1) were also combined with the initial dose (at time = 0). In addition, for
subjects with a concentration outcome available within the first hour, we considered that this was observed at the \jc{same} time \jc{as} the initial dose. We then created the cumulative dose variable and a binary variable indicating whether or not there was a visit (when the outcome was observed) for all time units, to enable the use of the proposed methods.

\subsection{Results}
\begin{figure}[h!]
    \centering
    \caption{Histogram and normal, gamma and log-normal densities of the initial received dose}
    \includegraphics[scale=0.7]{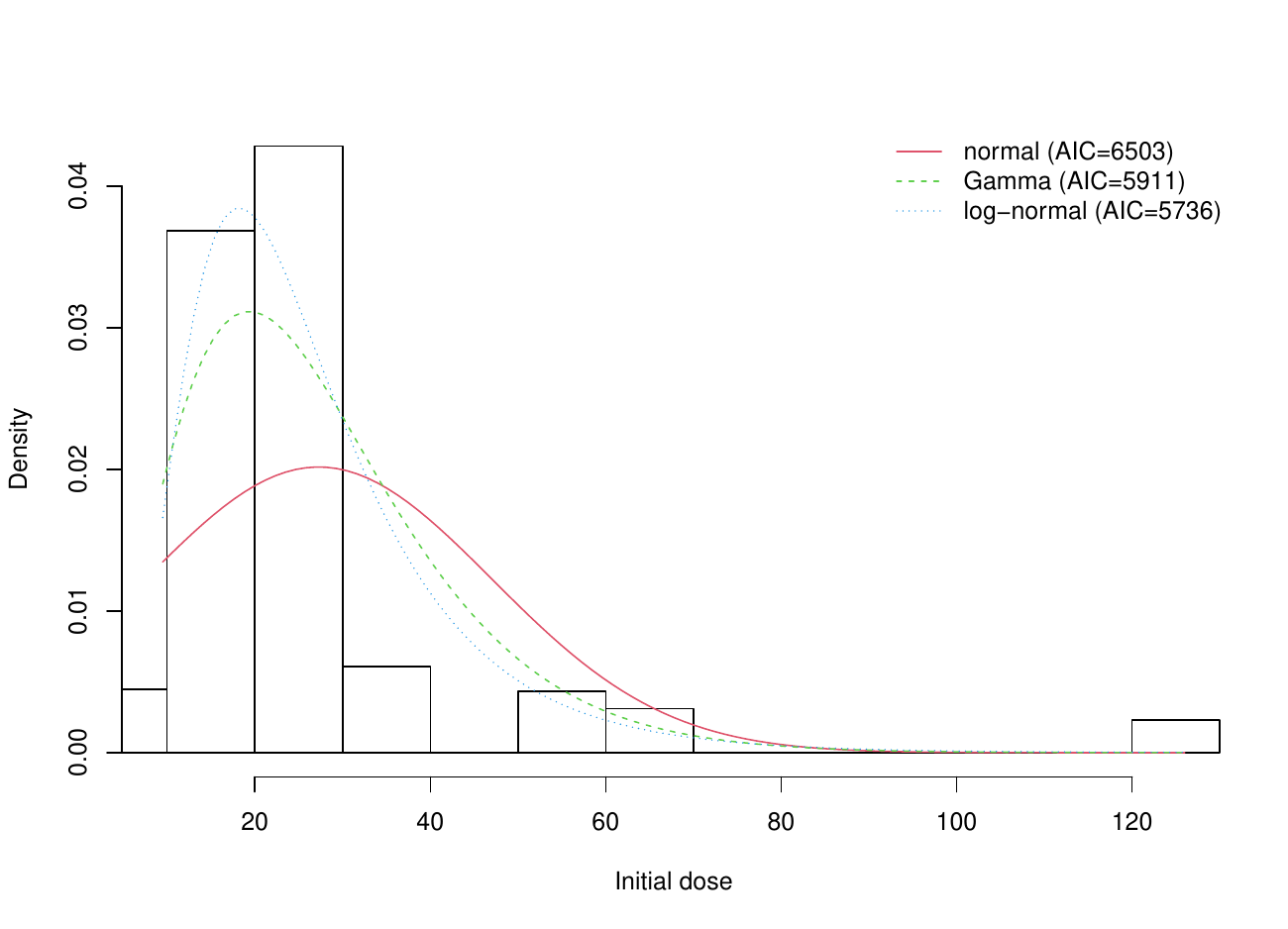}
    \label{app_densities}
\end{figure}

Table \ref{tab1} presents a description of the variables weight and Agpar score measured at study entry, for the 59 infants in the study. Statistics are separated according to whether the dose prescribed at baseline was below or above the sample median of 24 $\mu$g/kg. Characteristics for the \jc{entire} group are also presented. 
\begin{table}[h!]
    \caption{Descriptive statistics at time $0^1$}

    \centering
    \begin{tabular}{|c c|c|c|c|}
    \hline
         & &Dose $\leq$ 24 (n=33) & Dose $>$ 24 (n=26) & Total (n=59)\\
         \hline
       Weight & & $1.17 \pm 0.33$ & $1.98 \pm 0.79$& $1.53 \pm 0.71$ \\
       \hline
       Apgar score & & $7.06 \pm 2.57$& $7.42 \pm 2.25$& $7.22 \pm 2.42$ \\
       \hline
    \end{tabular}
    \label{tab1}

    \scriptsize{1. Results are presented as mean $\pm$ standard deviation}
\end{table} \\
We are interested in estimating the causal effect of increasing the cumulative dose by one $\mu$g/kg on the $\mu$g/L concentration of phenobarbital in a blood sample. To this end, the four estimators compared in the simulation study, OLS, IDT, IIV and IDEM, are used. For OLS, we perform a least squares regression of the blood concentration of phenobarbital on the cumulative dose \jc{corresponding to the same time}. The IDT estimator is obtained from a weighted least squares regression of the blood concentration on the cumulative dose, weighted by the IDT weights \eqref{poidsIDT}. Based on Figure \ref{app_densities}, we assume that the initial dose is distributed according to a log-normal distribution and that its mean depends on the weight and the Apgar score covariates; we use this model to obtain the IDT weights. Since the initial doses are not discrete, we did not assess the Poisson or negative binomial distributions. The densities displayed in Figure \ref{app_densities} were fitted using the {\tt{fitdistr}} function of the {\tt{fitdistrplus} R} package.  For the IIV weights, a proportional rate model that depended on the same covariates as the treatment model plus the cumulative dose was fitted. In all nuisance models, the variables (all treated as continuous) were included with a linear term only. The IDEM combined the IDT and IIV weights in weighted least squares equations.\\

Table \ref{tab:GLM_IDT} presents the estimated regression coefficients from the log-linear model for the initial dose as a function of weight and Apgar score. Both coefficient estimates are statistically significant at a 5\% level. The descriptive statistics of weight and Apgar score before and after IDT weighting are presented in Table \ref{tab:balance_IDT}. The values after IDT weighting correspond to those 
in a pseudo-population where there should no longer be differences in confounders
across different levels of exposure. We can see that both variables' averages get closer after IDT weighting, so that IDT weights address part of confounding. However, we still observe some slight differences in characteristics. This could be due to the presence of dose extreme values that are not accounted properly with the log-normal model. 

Table \ref{tab:IIV} shows the estimated coefficients for the cumulative administered dose, weight\jc{,} and Apgar score \jc variables{,} incorporated in the proportional rate model for the visits. The SE is obtained from the {\tt{R}} output of {\tt{coxph}}, which returns the inverse of the Hessian matrix in which the estimated coefficients have been incorporated. The confidence intervals (CI) are based on the assumption of normality of the estimators. 

Estimates of the causal effect of increasing the cumulative dose of phenobarbital by one $\mu$g/kg on its blood concentration in $\mu$g/L can be found in Table \ref{estimations}. There, we also present two different types of \jc{95\%} CI for the causal estimators: one based on the (standard) sandwich variance \citep{huber1967}, and one based on the sandwich variance for two-step estimators \citep{newey1994} which incorporates the variance of nuisance parameters estimation. Formulas for the corresponding variances are derived in Appendix \ref{Appendix}. The OLS, IDT, IIV and IDEM estimates were respectively 0.0876, 0.1350, 0.0667\jc{,} and 0.1194, and were all statistically significant. \textcolor{black}{The IDEM estimates that each one $\mu$g/kg increase in phenobarbital dosage leads to a 0.1194 $\mu$g/L increase in blood concentration on average.} We note that adjusting for \jc{the potential} confounding factors here led to estimate increase. However, the effect decreased when the presence of irregular observations was \jc{addressed via IIV weights}. \textcolor{black}{We note that in this setting, the two-step sandwich estimator led to variance estimates similar to those obtained from the simpler sandwich estimator (Table \ref{estimations}).}
\begin{table}[h!]
    \centering
    \caption{Linear model of the logarithm of the initial dose as a function of weight and Apgar score}
    \begin{tabular}{|c|c|c|c|c|c|}
            \hline
         & Coefficient  & Standard deviation  & 95\% CI &  P-value \\
         \hline
         Weight & 0.5937 & 0.0173 & $\left[0.5598,0.6276 \right]$&$<0.05$ \\
         \hline
         Apgar score & -0.0336 & 0.0048 & $\left[-0.0430, -0.0242 \right]$&  $<0.05$\\
         \hline
    \end{tabular}
    \label{tab:GLM_IDT}
\end{table}

\begin{table}[h!]
    \centering
    \caption{Descriptive statistics of weight and Apgar score before and after IDT weighting, separated by quartiles of initial dose$^1$}
    \begin{tabular}{|c|c|c|c|c|c|}
    \hline
    &   & 1st quartile & 2nd quartile & 3rd quartile & 4th quartile  \\
    \hline
     Before IDT & n   & 185 & 185 & 184 & 184 \\
     \cline{2-6}
     & Weight   & $1.17 \pm 0.38$ & $1.16 \pm 0.29$ & $1.36 \pm 0.30$ & $2.26 \pm 0.80$ \\
     \cline{2-6} 
      &Apgar score & $6.69 \pm 3.30$ & $7.23 \pm 1.55$ & $8.03 \pm 1.21$ &
     $6.70 \pm 2.64$ \\
     \hline
     After IDT & n & 184.06 & 135.95 & 179.32 & 98.08 \\
     \cline{2-6} 
     & Weight   & $1.24 \pm 0.36$ & $1.24 \pm 0.33$ & $1.54 \pm 0.50$ & $1.95 \pm 0.60$ \\
     \cline{2-6} 
      &Apgar score & $5.72 \pm 3.67$ & $7.46 \pm 1.53$ & $7.76 \pm 1.36$ &
     $7.61 \pm 2.19$ \\
     \hline
    \end{tabular}
    \scriptsize{1. Results are presented as mean $\pm$ standard deviation}
    \label{tab:balance_IDT}
\end{table}

\begin{table}[h!]
    \centering
    \caption{Proportional rate model for visits as a function of cumulative dose, weight, and Apgar score}
    \begin{tabular}{|c|c|c|c|c|c|c|}
            \hline
         & Coefficient  & Standard deviation & Exp(coefficient) & 95\% CI &  P-value \\
         \hline
         Cumulated dose & -0.0122  &  0.0067 & 0.9879 & $\left[0.9751,1.0008 \right]$&  0.0669 \\
         \hline 
         Weight &  0.4296 & 0.2525 &  1.5366 & $\left[0.9368,2.5205 \right]$&0.0889 \\
         \hline
         Apgar score & -0.0422  & 0.0371 & 0.9587 & $\left[0.8913,1.0310 \right]$&  0.2556 \\
         \hline
    \end{tabular}
    \label{tab:IIV}
\end{table}

\begin{table}[h!]
    \caption{Estimates of the causal effect on blood concentration of increasing the cumulative dose of one unit when using OLS, IDT, IIV and IDEM estimators}

    \centering
    \begin{tabular}{|c|c|c|c|c|c|c|}
    \hline
     & Estimate & Standard error$^1$& 95\% CI$^1$& Standard error$^2$ & 95\% CI$^2$  \\
    \hline
    $\hat{\beta}_{OLS}$ & 0.0876 &0.0175& $\left[0.0534,0.1219 \right]$&$-$&$-$\\
    \hline
    $\hat{\beta}_{IDT}$ & 0.1350 & 0.0489 & $\left[0.0392,0.2309  \right]$&0.0490&$\left[0.0390,0.2310\right]$\\
    \hline
    $\hat{\beta}_{IIV}$& 0.0667  & 0.0116  & $\left[0.0440  ,0.0894 \right]$&0.0108&$\left[0.0455,0.0879  \right]$\\
    \hline
    $\hat{\beta}_{IDEM}$ & 0.1194 & 0.0497  & $\left[0.0219   ,0.2168\right]$&0.0491 & $\left[0.0231   ,0.2156\right]$\\
    \hline
    \end{tabular}
    \label{estimations}

    \scriptsize{1. with sandwich variance} \\
    \scriptsize{2. with sandwich variance for two-step estimators}
\end{table}

\section{Discussion}\label{sectionDiscussion}
\noindent
We \jc{have proposed} a novel methodology for estimating the causal effect of a cumulative exposure on a continuous outcome for longitudinal studies affected by time-fixed confounders and irregular (outcome) visits. The IDT and IIV weights were used in estimating equations to address the two sources of bias and obtain the IDEM. Using the properties of two-step estimators, we derived a sketch-proof of its asymptotic distribution. 

The performance of OLS, IDT, IIV and IDEM estimators was compared through \jccc{a large simulation study}. As expected, the original IDEM (no truncation, no FSW) had the smallest empirical bias in all confounding and irregular visit scenarios considered. For the first time, we assessed in simulations the use of FSW for IIV weights, which led, as expected, to a decrease in IDEM variance with a slight cost in bias. We compared different data-generating mechanisms for the initial dose, including different models (normal, Poisson) and discussed how to model IDT weights when the dose is not normally distributed. The four estimators were further applied to the {\tt{Phenobarb}} dataset to analyze the effect of cumulative phenobarbital intake in infants on their blood phenobarbital concentration. Interestingly, we found that the dose would be best modeled by a log-normal distribution and computed IDT weights as a function of the corresponding (conditional) densities. The resulting causal estimates varied across the four estimators: accounting for confounding factors led to higher estimates, while accounting for irregular visits tended to decrease the estimates. IDEM led to an estimate of 0.1194, that is, increasing the dose of 1 $\mu$g/kg of phenobarbital leads to a 0.1194 $\mu$g/L increase of this medication in blood concentration. The result was statistically significant.  

\jc{The consistency of the IDEM} for the causal effect of a one-unit increase in exposure \jc{relies} on causal assumptions. First, conditional on the confounders, the exposure must be independent of \jc{the} potential outcomes. Similarly, conditional on its predictors, the visit indicator must be independent of the observed outcome \jc{at each time}. The assumptions of exposure and visit positivity must also be respected. In addition, the observed outcome must be equal to the potential outcome corresponding to the exposure received, which implies a well defined exposure. Finally, for the IDEM estimator to be \jc{consistent}, the exposure and visit models must be correctly specified. All confounding factors must therefore be available \jc{and chosen correctly, along with their right format in the exposure model}. We also made the assumption that each increase of one unit of dose impacts the outcome in the same way, and that the dose distribution  \textcolor{black}{can be modeled using a parametric distribution that varies for each set of confounders}. 


Our estimator is useful for contexts in which the exposure's cumulative effect ultimately cures the patient, i.e., our method assumes that once the \jc{full} prescribed dose has been given, the outcome of interest remains fixed at \jc{a final} value until the end of follow-up. \jccc{Future work will relax this assumption to allow more flexible relationships between the exposure and outcome.}



\newpage
\bibliography{biblio}

@article {neyman1923,
    AUTHOR = {Splawa-Neyman, Jerzy},
     TITLE = {On the Application of Probability Theory to Agricultural Experiments. {E}ssay on Principles. {S}ection 9},
      NOTE = {Translated from Polish and edited by D. M. Dabrowska and
              T. P. Speed (1990)},
   JOURNAL = {Statistical Science},
  FJOURNAL = {Statistical Science. A Review Journal of the Institute of
              Mathematical Statistics},
    VOLUME = {5},
      YEAR = {1923},
    NUMBER = {4},
     PAGES = {465--472}

}

@article{saul2020calculus,
  title={The calculus of {M}-estimation in {R} with geex},
  author={Saul, Bradley C and Hudgens, Michael G},
  journal={Journal of Statistical Software},
  volume={92},
  number={2},
  pages={10--18637},
  year={2020}
}

@article{rubin1974,
  title={Estimating causal effects of treatments in randomized and nonrandomized studies.},
  author={Rubin, Donald B},
  journal={Journal of Educational Psychology},
  volume={66},
  number={5},
  pages={688},
  year={1974},
  publisher={American Psychological Association}
}

@book{whatif,
  author    = {Hern{\'a}n, Miguel A and Robins, James M},
  title     = {Causal Inference: What If},
  year      = {2020},
  publisher = {Chapman \& Hall/CRC},
  address   = {Boca Raton}
}

@article{chang2003,
  title={Antihypertensive medication class and pulse pressure in the elderly: analysis based on the third National Health and Nutrition Examination Survey},
  author={Chang, Joseph J and Luchsinger, Jose A and Shea, Steven},
  journal={The American Journal of Medicine},
  volume={115},
  number={7},
  pages={536--542},
  year={2003},
  publisher={Elsevier}
}

@article{greenland2001,
  title={Confounding in health research},
  author={Greenland, Sander and Morgenstern, Hal},
  journal={Annual Review of Public Health},
  volume={22},
  number={1},
  pages={189--212},
  year={2001},
  publisher={Annual Reviews 4139 El Camino Way, PO Box 10139, Palo Alto, CA 94303-0139, USA}
}

@article{lokku2020,
  title={Summarizing the extent of visit irregularity in longitudinal data},
  author={Lokku, Armend and Lim, Lily S and Birken, Catherine S and Pullenayegum, Eleanor M and TARGet Kids! Collaboration},
  journal={BMC Medical Research Methodology},
  volume={20},
  number={1},
  pages={135},
  year={2020},
  publisher={Springer}
}

@article{pullenayegum2016,
  title={Longitudinal data subject to irregular observation: a review of methods with a focus on visit processes, assumptions, and study design},
  author={Pullenayegum, Eleanor M and Lim, Lily SH},
  journal={Statistical Methods in Medical Research},
  volume={25},
  number={6},
  pages={2992--3014},
  year={2016},
  publisher={SAGE Publications Sage UK: London, England}
}

@article{coulombe2021,
  title={Weighted regression analysis to correct for informative monitoring times and confounders in longitudinal studies},
  author={Coulombe, Janie and Moodie, Erica EM and Platt, Robert W},
  journal={Biometrics},
  volume={77},
  number={1},
  pages={162--174},
  year={2021},
  publisher={Wiley Online Library}
}

@article{coulombe2024,
  title={Multiply robust estimation of marginal structural models in observational studies subject to covariate-driven observations},
  author={Coulombe, Janie and Yang, Shu},
  journal={Biometrics},
  volume={80},
  number={3},
  pages={ujae065},
  year={2024},
  publisher={Oxford University Press}
}

@article{pullenayegum2023,
  title={Causal inference with longitudinal data subject to irregular assessment times},
  author={Pullenayegum, Eleanor M and Birken, Catherine and Maguire, Jonathon and TARGet Kids! Collaboration},
  journal={Statistics in Medicine},
  volume={42},
  number={14},
  pages={2361--2393},
  year={2023},
  publisher={Wiley Online Library}
}

@article{imbens2004,
  title={Nonparametric estimation of average treatment effects under exogeneity: A review},
  author={Imbens, Guido W},
  journal={Review of Economics and Statistics},
  volume={86},
  number={1},
  pages={4--29},
  year={2004},
  publisher={MIT Press 238 Main St., Suite 500, Cambridge, MA 02142-1046, USA journals~…}
}

@article{clouth2025,
  title={Causal inference for latent Markov models using the parametric G-Formula},
  author={Clouth, Felix J and Bijlsma, Maarten J and Pauws, Steffen and Vermunt, Jeroen K},
  journal={Sociological Methods \& Research},
  pages={00491241251377068},
  year={2025},
  publisher={SAGE Publications Sage CA: Los Angeles, CA}
}

@article{hiu2025,
  title={Targeting a hypothetical estimand based on adherence with the parametric g-formula: A post hoc secondary analysis of the MET-PREVENT randomised controlled trial},
  author={Hiu, Shaun and Wilson, Nina and Wilson, Kevin and Lin, Nan and Witham, Miles D and Wason, James MS and MET-PREVENT Study Group},
  journal={medRxiv},
  pages={2025--07},
  year={2025},
  publisher={Cold Spring Harbor Laboratory Press}
}

@article{horvitz1952,
  title={A generalization of sampling without replacement from a finite universe},
  author={Horvitz, Daniel G and Thompson, Donovan J},
  journal={Journal of the American Statistical Association},
  volume={47},
  number={260},
  pages={663--685},
  year={1952},
  publisher={Taylor \& Francis}
}

@article{rosenbaum1983,
  title={The central role of the propensity score in observational studies for causal effects},
  author={Rosenbaum, Paul R and Rubin, Donald B},
  journal={Biometrika},
  volume={70},
  number={1},
  pages={41--55},
  year={1983},
  publisher={Oxford University Press}
}

@incollection{robins2000,
  title={Marginal structural models versus structural nested models as tools for causal inference},
  author={Robins, James M},
  booktitle={Statistical Models in Epidemiology, the Environment, and Clinical Trials},
  pages={95--133},
  year={2000},
  publisher={Springer}
}

@article{lin2001,
  title={Semiparametric and nonparametric regression analysis of longitudinal data},
  author={Lin, Danyu Y and Ying, Zhiliang},
  journal={Journal of the American Statistical Association},
  volume={96},
  number={453},
  pages={103--126},
  year={2001},
  publisher={Taylor \& Francis}
}

@article{buzkova2009,
  title={Semiparametric modeling of repeated measurements under outcome-dependent follow-up},
  author={B{\r{u}}{\v{z}}kov{\'a}, Petra and Lumley, Thomas},
  journal={Statistics in Medicine},
  volume={28},
  number={6},
  pages={987--1003},
  year={2009},
  publisher={Wiley Online Library}
}

@article{lin2004,
  title={Analysis of longitudinal data with irregular, outcome-dependent follow-up},
  author={Lin, Haiqun and Scharfstein, Daniel O and Rosenheck, Robert A},
  journal={Journal of the Royal Statistical Society Series B: Statistical Methodology},
  volume={66},
  number={3},
  pages={791--813},
  year={2004},
  publisher={Oxford University Press}
}

@article{newey1994,
  title={Large sample estimation and hypothesis testing},
  author={Newey, Whitney K and McFadden, Daniel},
  journal={Handbook of Econometrics},
  volume={4},
  pages={2111--2245},
  year={1994},
  publisher={Elsevier}
}

@book{pinheiro2000,
  title={Mixed-effects models in S and S-PLUS},
  author={Pinheiro, Jos{\'e} C and Bates, Douglas M},
  year={2000},
  publisher={Springer}
}

@article{bedard1984,
  title={Effect of prophylactic phenobarbital on intraventricular hemorrhage in high-risk infants},
  author={Bedard, Mary P and Shankaran, Seetha and Slovis, Thomas L and Pantoja, Alfonso and Dayal, Bimleshwar and Poland, Ronald L},
  journal={Pediatrics},
  volume={73},
  number={4},
  pages={435--439},
  year={1984},
  publisher={American Academy of Pediatrics}
}

@article{donn1981,
  title={Prevention of intraventricular haemorrhage in preterm infants by phenobarbitone: a controlled trial},
  author={Donn, StevenM and Roloff, DietrichW and Goldstein, GaryW},
  journal={The Lancet},
  volume={318},
  number={8240},
  pages={215--217},
  year={1981},
  publisher={Elsevier}
}

@article{svenningsen1982,
  title={Brain-orientated intensive care treatment in severe neonatal asphyxia. Effects of phenobarbitone protection.},
  author={Svenningsen, NW and Blennow, G and Lindroth, M and G{\"a}ddlin, PO and Ahlstr{\"o}m, H},
  journal={Archives of Disease in Childhood},
  volume={57},
  number={3},
  pages={176--183},
  year={1982},
  publisher={BMJ Publishing Group Ltd and Royal College of Paediatrics and Child Health}
}

@article{grasela1985,
  title={Neonatal population pharmacokinetics of phenobarbital derived from routine clinical data},
  author={Grasela Jr, Thaddeus H and Donn, Steven M},
  journal={Developmental Pharmacology and Therapeutics},
  volume={8},
  number={6},
  pages={374--383},
  year={1985},
  publisher={S. Karger AG Basel, Switzerland}
}

@article{apgar2015,
  title={The apgar score},
  author={{American Academy of Pediatrics Committee on Fetus and Newborn} and {American College of Obstetricians and Gynecologists Committee on Obstetric Practice} and Watterberg, Kristi L and Aucott, Susan and Benitz, William E and Cummings, James J and Eichenwald, Eric C and Goldsmith, Jay and Poindexter, Brenda B and Puopolo, Karen and others},
  journal={Pediatrics},
  volume={136},
  number={4},
  pages={819--822},
  year={2015},
  publisher={American Academy of Pediatrics Elk Grove Village, IL, USA}
}

@inproceedings{huber1967,
  title={The behavior of maximum likelihood estimates under nonstandard conditions},
  author={Huber, Peter J and others},
  booktitle={Proceedings of the Fifth Berkeley Symposium on Mathematical Statistics and Probability},
  volume={1},
  number={1},
  pages={221--233},
  year={1967},
  organization={Berkeley, CA}
}

@article{desai2017propensity,
  title={A propensity score based fine stratification approach for confounding adjustment when exposure is infrequent},
  author={Desai, Rishi J and Rothman, Kenneth J and Bateman, Brian T and Hernandez-Diaz, Sonia and Huybrechts, Krista F},
  journal={Epidemiology (Cambridge, Mass.)},
  volume={28},
  number={2},
  pages={249},
  year={2017}
}

@article{tompkins2025flexible,
  title={On flexible inverse probability of treatment and intensity weighting: Informative censoring, variable selection, and weight trimming},
  author={Tompkins, Grace and Dubin, Joel A and Wallace, Michael},
  journal={Statistical Methods in Medical Research},
  volume={34},
  number={5},
  pages={915--937},
  year={2025},
  publisher={SAGE Publications, Sage UK: London, England}
}
\newpage
\appendix

\section{Asymptotic distribution of the $\boldsymbol{\hat \beta_{\text{IDEM}}}$ estimator}\label{Appendix} 

This section closely follows Appendix C of the paper by Coulombe, Moodie, and Platt \citep{coulombe2021}.\\

Based on the theory of two-step estimators introduced in 1994 by Newey and McFadden \citep{newey1994}, it is possible to determine the asymptotic distribution of IDEM. Two-step estimators first depend on the estimation of a vector of nuisance parameters in a first step. In our case, this first step is the estimation of the nuisance parameters used for the IDT and IIV weights. In the second step, the parameter of interest, or the causal effect in our case, is estimated by introducing the estimates of the nuisance parameters from the first stage into the estimation equations for the parameter of interest. The following calculations assume that $D_i|\mathbf{K}_i$ is normal, with nuisance parameter $\boldsymbol{\alpha}$.\\

For a semiparametric two-step estimator $\boldsymbol{\hat \beta_{\text{IDEM}}}$ and a vector of true parameters $\boldsymbol{\beta_*}$, Newey and McFadden showed that  
\begin{align}
    \sqrt{n}\left(\boldsymbol{\hat \beta_{\text{IDEM}}}-\boldsymbol{\beta_*}\right) \xrightarrow{d}  \mathcal{N}\left(\mathbf0,\boldsymbol \Sigma\right) \nonumber,
\end{align}
where
\begin{align}
    \boldsymbol{\Sigma} = \mathbf{G}_\beta^{-1} \text{E}\left\{[\mathbf{g}(\mathbf{o};\boldsymbol{\beta_*},\boldsymbol{\phi_*})-\mathbf{G}_\phi\mathbf{M}^{-1}\mathbf{m}(\mathbf{o};\boldsymbol{\phi_*})][\mathbf{g}(\mathbf{o};\boldsymbol{\beta_*},\boldsymbol{\phi_*})-\mathbf{G}_\phi\mathbf{M}^{-1}\mathbf{m}(\mathbf{o};\boldsymbol{\phi_*})]^\intercal\right\}\mathbf{G}_\beta^{-1} \nonumber
\end{align}
and 
\begin{align*}
    &\mathbf{G}_\beta = \text{E}\left[\nabla_\beta\mathbf{g}(\mathbf{o};\boldsymbol{\beta_*},\boldsymbol{\phi_*})\right],\\
    & \mathbf{G}_\phi = \text{E}\left[\nabla_\phi\mathbf{g}(\mathbf{o};\boldsymbol{\beta_*},\boldsymbol{\phi_*})\right],\\
    & \mathbf{M}= \text{E}\left[\nabla_\phi\mathbf{m}(\mathbf{o};\boldsymbol{\phi_*})\right].
\end{align*}

In these equations, $\mathbf{o}_i(t)= \{D_i, A_i(t), Y_i(t), dN_i(t), \textbf{K}_i, \textbf{V}_i(t)\}$ are the data at time $t$ and $\mathbf{o}$ are the data at all times, including those without visits, for all subjects. The terms $\mathbf{g}(\mathbf{o};\boldsymbol{\beta_*},\boldsymbol{\phi_*})$ and $\mathbf{m}(\mathbf{o};\boldsymbol{\phi_*})$ are respectively the estimating equations for the true parameters of interest $\boldsymbol{\beta}_*$ et nuisance parameters $\boldsymbol \phi_* = \begin{pmatrix}
    \boldsymbol{\alpha}_* & \boldsymbol{\gamma}_*
\end{pmatrix}$. From \eqref{beta_IDEM}, the estimating equations are defined as 
\begin{align*}
    &\mathbf{g}_i(\mathbf{o}_i(t);\boldsymbol{\hat \beta},\boldsymbol{\hat \phi}, \hat \sigma^2) =\mathbf{g}_i(\mathbf{o}_i(t);\boldsymbol{ \hat \beta},\boldsymbol{\hat \alpha}, \boldsymbol{\hat \gamma},\hat \sigma^2) = \begin{bmatrix}
\omega_{IDT,i}(\boldsymbol{\hat\alpha}, \hat \sigma^2)\omega_{IIV,i}(t;\boldsymbol{\hat \gamma})\left[Y_i(t) - \boldsymbol{\hat \beta}^\intercal \mathbf{A}_i(t)\right] \\\omega_{IDT,i}(\boldsymbol{\hat\alpha},\hat \sigma^2)\omega_{IIV,i}(t;\boldsymbol{\hat \gamma})\left[Y_i(t) - \boldsymbol{\hat \beta}^\intercal\mathbf{A}_i(t)\right]A_i(t)
    \end{bmatrix}, \\
    \\
   &\mathbf{m}_i(\mathbf{o}_i(t);\boldsymbol{\hat \phi}) =\mathbf{m}_i(\mathbf{o}_i(t);\boldsymbol{\hat \alpha},\boldsymbol{\hat \gamma_{aug}}) = \begin{bmatrix}
       \left(D_i - \boldsymbol{\hat \alpha^\intercal}\mathbf{K}_i^\dagger\right)K_{i1}^\dagger \\
       \left(D_i - \boldsymbol{\hat \alpha^\intercal}\mathbf{K}_i^\dagger\right)K_{i2}^\dagger \\
       ...\\
        \left(D_i - \boldsymbol{\hat \alpha^\intercal}\mathbf{K}_i^\dagger\right)K_{ip}^\dagger \\
       \left\{dN_i(t) - \frac{\text{exp}[\boldsymbol{\hat \gamma^\intercal_{aug}}\mathbf{V}_i^\dagger(t)]}{1+\text{exp}[\boldsymbol{\hat \gamma^\intercal_{aug}}\mathbf{V}_i^\dagger(t)]}\right\}V_{i1}^\dagger(t) \\
       \left\{dN_i(t) - \frac{\text{exp}[\boldsymbol{\hat \gamma^\intercal_{aug}}\mathbf{V}_i^\dagger(t)]}{1+\text{exp}[\boldsymbol{\hat \gamma^\intercal_{aug}}\mathbf{V}_i^\dagger(t)]}\right\}V_{i2}^\dagger(t) \\
       ... \\
       \left\{dN_i(t) - \frac{\text{exp}[\boldsymbol{\hat \gamma^\intercal_{aug}}\mathbf{V}_i^\dagger(t)]}{1+\text{exp}[\boldsymbol{\hat \gamma^\intercal_{aug}}\mathbf{V}_i^\dagger(t)]}\right\}V_{iq}^\dagger(t) 
   \end{bmatrix},
\end{align*}
where $\mathbf{K_i^\dagger}$ and $\mathbf{V_i^\dagger(t)}$ are respectively the vectors of confounders and visit predictors augmented by a first column of 1. We assume that there are $p$ confounders and $q$ visit predictors (including, in these numbers, the constant for estimating the intercept).

For $\mathbf{m_i}(\mathbf{o}(\mathbf{t});\boldsymbol{\hat \phi})$, the estimated parameters $\boldsymbol{\hat \alpha}$ come from the linear model $\text{E}\left[D_i|\mathbf{K}_i;\boldsymbol{\hat \alpha}\right] = \boldsymbol{\boldsymbol{\hat \alpha}^\intercal}\mathbf{K}_i^\dagger$ and $\boldsymbol{\hat \gamma_{aug}}$ from $\text{P}\left[dN_i(t)=1| \mathbf{V}_i(t);\boldsymbol{\hat \gamma_{aug}}\right]= \text{expit}\left(\boldsymbol{\hat \gamma_{aug}}^\intercal\mathbf{V}_i(t)\right)$. The parameters $\boldsymbol{\hat \gamma_{aug}}$ represent the parameters $\boldsymbol{\hat \gamma}$ of \eqref{poidsIIV} augmented by the intercept of the visit model with the design matrix $\mathbf{V^\dagger(t)} $, since we are using a logistic regression model for visits (which contains an intercept) rather than the proportional rate model. The parameters $\boldsymbol{ \hat \alpha}$ correspond to those presented in \eqref{poidsIDT}, which already contain an intercept. \\

For the estimation of the matrix $\mathbf{G_\beta}$, we then have
\begin{align*}
    \mathbf{\hat G}_{\beta,n} = \begin{bmatrix}
        -\frac{1}{n_v}\sum_{i=1}^n\int_0^\tau \omega_{IDT,i}(\boldsymbol{\hat\alpha}, \hat \sigma^2)\omega_{IIV,i}(t;\boldsymbol{\hat \gamma})\mathbf{A}_i(t)^\intercal dN_i(t) \\
        -\frac{1}{n_v}\sum_{i=1}^n\int_0^\tau \omega_{IDT,i}(\boldsymbol{\hat\alpha},\hat \sigma^2)\omega_{IIV,i}(t;\boldsymbol{\hat \gamma})\mathbf{A}_i(t)^\intercal A_i(t)dN_i(t)
    \end{bmatrix},
\end{align*}
where $n_v$ is the number of rows in the dataset where $dN_i(t)=1$, or the number of rows where an outcome $Y_i(t)$ is observed among all individuals $i$ and all times $t \in [0,\tau]$. For the matrix $\mathbf{G}_\phi$, the estimate is obtained from 
\begin{align*}
    \mathbf{\hat G}_{\phi,n} = \begin{bmatrix}
        \mathbf{A} & \mathbf{B} 
    \end{bmatrix},
\end{align*}
where
\begin{align*}
    \mathbf{A} = \begin{bmatrix}
-\frac{1}{n_r}\sum_{i=1}^n\int_0^\tau\omega_{IDT,i}(\boldsymbol{\hat\alpha},\hat \sigma^2)\frac{1}{\hat\sigma^2}\left(d-\boldsymbol{\hat \alpha}^\intercal\mathbf{K}_i^\dagger\right)\omega_{IIV,i}(t;\boldsymbol{\hat \gamma})\left[Y_i(t) - \boldsymbol{\hat \beta}\mathbf{A}_i(t)\right]{\mathbf{K}_i^\dagger}^\intercal dN_i(t)\\
-\frac{1}{n_r}\sum_{i=1}^n\int_0^\tau\omega_{IDT,i}(\boldsymbol{\hat\alpha},\hat \sigma^2)\frac{1}{\hat\sigma^2}\left(d-\boldsymbol{\hat \alpha}^\intercal\mathbf{K}_i^\dagger\right)\omega_{IIV,i}(t;\boldsymbol{\hat \gamma})\left[Y_i(t) - \boldsymbol{\hat \beta}\mathbf{A}_i(t)\right]A_i(t){\mathbf{K}_i^\dagger}^\intercal dN_i(t)
    \end{bmatrix} 
\end{align*}
and
\begin{align*}
 \mathbf{B} = \begin{bmatrix}
     -\frac{1}{n_r}\sum_{i=1}^n\int_0^\tau \omega_{IDT,i}(\boldsymbol{\hat\alpha},\hat \sigma^2)\omega_{IIV,i}(t;\boldsymbol{\hat \gamma})\left(Y_i(t)- \boldsymbol{\hat \beta}\mathbf{A}_i(t)\right){\mathbf{V}_i(t)^\dagger}^\intercal dN_i(t) \\
     -\frac{1}{n_r}\sum_{i=1}^n\int_0^\tau \omega_{IDT,i}(\boldsymbol{\hat\alpha},\hat \sigma^2)\omega_{IIV,i}(t;\boldsymbol{\hat \gamma})\left(Y_i(t)- \boldsymbol{\hat \beta}\mathbf{A}_i(t)\right)A_i(t){\mathbf{V}_i(t)^\dagger}^\intercal dN_i(t)
 \end{bmatrix}.
\end{align*}\\
In these matrices, $n_r$ is the total number of rows in the dataset. The estimator $\hat\sigma^2$ is the estimate of the variance parameter of the normal distribution of $D_i|\mathbf{K}_i$. Finally, the estimation of $\mathbf{M}$ is done using 
\begin{align*}
    \mathbf{\hat M}_n = \begin{bmatrix}
        \mathbf{C} & \mathbf{0} \\
        \mathbf{0} & \mathbf{D}
    \end{bmatrix},
\end{align*} 
where
\begin{align*}
    \mathbf{C} = \begin{bmatrix}
   -\frac{1}{n_r}\sum_{i=1}^n\int_0^\tau K_{i1}^\dagger\mathbf{K_i^\dagger}^\intercal dt\\
   -\frac{1}{n_r}\sum_{i=1}^n\int_0^\tau K_{i2}^\dagger\mathbf{K_i^\dagger}^\intercal dt\\
   ... \\
   -\frac{1}{n_r}\sum_{i=1}^n\int_0^\tau K_{ip}^\dagger\mathbf{K_i^\dagger}^\intercal dt
\end{bmatrix}
\end{align*}
and
\begin{align*}
    \mathbf{D} = \begin{bmatrix}
        \frac{1}{n_r}\sum_{i=1}^n\int_0^\tau \frac{-\text{exp}[\boldsymbol{\hat \gamma'_{aug}}\mathbf{V_i^\dagger(t)}]}{\left\{1+\text{exp}[\boldsymbol{\hat \gamma'_{aug}}\mathbf{V_i^\dagger(t)}]\right\}^2}V_{i1}^\dagger(t)\mathbf{V_i^\dagger(t)}^\intercal dt\\
        \frac{1}{n_r}\sum_{i=1}^n\int_0^\tau \frac{-\text{exp}[\boldsymbol{\hat \gamma'_{aug}}\mathbf{V_i^\dagger(t)}]}{\left\{1+\text{exp}[\boldsymbol{\hat \gamma'_{aug}}\mathbf{V_i^\dagger(t)}]\right\}^2}V_{i2}^\dagger(t)\mathbf{V_i^\dagger(t)}^\intercal dt\\
        ... \\
        \frac{1}{n_r}\sum_{i=1}^n\int_0^\tau \frac{-\text{exp}[\boldsymbol{\hat \gamma'_{aug}}\mathbf{V_i^\dagger(t)}]}{\left\{1+\text{exp}[\boldsymbol{\hat \gamma'_{aug}}\mathbf{V_i^\dagger(t)}]\right\}^2}V_{iq}^\dagger(t)\mathbf{V_i^\dagger(t)}^\intercal dt\\
    \end{bmatrix}.
\end{align*}\\
The estimate of the matrix $\boldsymbol{\Sigma}$ is thus
\begin{align*}
   \boldsymbol{\hat \Sigma}  = \frac{1}{n_r}\mathbf{ \hat G}_{\beta,n}^{-1} \left\{[\mathbf{g}(\mathbf{o};\boldsymbol{\hat \beta},\boldsymbol{\hat \phi},\hat \sigma^2)-\mathbf{\hat G}_{\phi,n}\mathbf{\hat M}_n^{-1}\mathbf{m}(\mathbf{o};\boldsymbol{\hat \phi})][\mathbf{g}(\mathbf{o};\boldsymbol{\hat \beta},\boldsymbol{\hat \phi},\hat \sigma^2)-\mathbf{\hat G}_{\phi,n}\mathbf{\hat M}_n^{-1}\mathbf{m}(\mathbf{o};\boldsymbol{\hat \phi})]^\intercal\right\}\mathbf{ \hat G}_{\beta,n}^{-1}. 
\end{align*}

It is important to note that we are making two significant simplifications in this development for the two-step sandwich variance, which will affect the estimation of the two-stage sandwich variance and mean that the asymptotic variance is not exact. The first simplification consists of using estimating equations of a logistic regression for visits, rather than a proportional rate model, which are easier to derive and incorporate into the calculation. Coulombe et al. \citep{coulombe2021} obtained sandwich variance results under the logistic model that are very similar to the empirical variance, under a visit generation mechanism using the proportional rate model. Furthermore, we did not consider the IDT weights stabilizer in the sandwich variance (neither in the estimating equations for the nuisance parameters as well as in the weights $\omega_{IDT,i}(\boldsymbol{\hat\alpha} $) and did not consider the estimation variance due to the estimation of the parameter $\sigma^2$.

\end{document}